\documentclass[aps, %
reprint,
 amsmath,amssymb,
 aps,
pra,
]{revtex4-2}

\usepackage{graphicx}% Include figure files
\usepackage{dcolumn}% Align table columns on decimal point
\usepackage{bm}% bold math
\usepackage[utf8]{inputenc}
\usepackage[T1]{fontenc}
\usepackage[english]{babel}
\usepackage{mathtools}
\usepackage[nopatch=footnote]{microtype}
\usepackage{tikz}
\usepackage{amsthm}

\newcommand{\cA}{\mathcal A}
\newcommand{\cH}{\mathcal H}

\newcommand{\AL}{\mathrm{AL}}
\newcommand{\triv}{\mathrm{triv}}

\newcommand{\AG}{\overline{\mathcal{A}/\mathcal{G}}}
\newcommand{\Ltwo}{\mathcal{L}_2}
\newcommand{\Jt}{\widetilde{J}}

\newtheorem{theorem}{Theorem}
\newtheorem{lemma}{Lemma}
\newtheorem{proposition}{Proposition}

\newtheorem{remark}{Remark}

\usepackage[colorlinks=true, 
            linkcolor=blue, 
            citecolor=blue, 
            urlcolor=blue,
            pdfborder={0 0 0},
            bookmarks=false]{hyperref}

\begin{document}

\title{Algebraic states and width limits in abelian loop kinematics}
\author{Alejandro Corichi}
\email{corichi@matmor.unam.mx}
\affiliation{Centro de Ciencias Matemáticas, Universidad Nacional Autónoma de México, Campus Morelia, A. Postal 61-3, Morelia, Michoacán, México}
\author{Juan José Martínez Valladares}
\email{2133021g@umich.mx}
\affiliation{Universidad Michoacana de San Nicolás de Hidalgo, Ciudad Universitaria, Morelia, Michoacán, México}

\date{\today}

\begin{abstract}
We compare the Fock vacuum of the Maxwell field with the
Ashtekar--Lewandowski state on a common \(C^*\)-algebra generated by the
holonomies of unsmeared loops. On this algebra we define a one-parameter
family of states \(\omega_r\): the value \(\omega_r(H_\alpha)\) is the
average of the holonomy of a sharp loop \(\alpha\) over the Fock vacuum
coarse-grained at the scale \(r\), a Gaussian ensemble of smooth
connections; equivalently, it is the Fock vacuum expectation value of the
holonomy of the Gaussian-smeared loop. We show that \(\omega_r\) converges
in the weak-\(*\) topology to the trivial evaluation state as
\(r\to\infty\) and to the Ashtekar--Lewandowski state as \(r\to0\). The
latter is the expected outcome of removing the coarse-graining: the same
limit gives back the Fock vacuum on smooth smeared fields, whereas the phase
fluctuations of sharp loops diverge. For currents on finite graphs,
including tangential contacts at vertices and integer multiplicities, we
prove that \(-\log\omega_r(H_J)\) grows as
\(\mathcal{L}_2(J)/(16\sqrt{\pi}\,r)\), with \(\mathcal{L}_2\) the
multiplicity-weighted length. In the corresponding GNS
representations, distinct holonomy characters become orthonormal as
\(r\to0\), while their differences become null as \(r\to\infty\). These
results concern states on the configuration algebra and do not imply a
unitary equivalence of the representations.
\end{abstract}

\maketitle

\section{Introduction}

The quantization of a field theory depends both on the algebra of observables chosen \cite{ashtekar} and on the algebraic state with which a representation is constructed. For the Maxwell field, Fock quantization starts from suitably smeared fields and leads to the usual description in terms of photon excitations \cite{Corichi1998FockMaxwell}. Loop quantization takes holonomies as configuration observables and leads to a non-regular polymer-type representation \cite{AshtekarRovelli1992LoopMaxwell,AshtekarIsham1992HolonomyAlgebras,AshtekarLewandowski1994Holonomy}. Comparing the associated Hilbert spaces directly can be difficult, in particular when the representations are not unitarily equivalent \cite{Velhinho2002InducedFockMeasures,AshtekarLewandowski2001PolymerFock,Thiemann2006Complexifier}. An alternative is to first compare the algebraic states that generate them. This strategy has been used to relate the Schr\"odinger and polymer representations of quantum mechanics \cite{CorichiVukasinacZapata2007Polymer}: Gaussian states on the Weyl algebra admit limits that define the polymer representations, and the inner products of vectors labeled by fixed algebra elements have well-defined limits, although no unitary map between the representations exists. Here we follow the same approach for the configuration observables of the Maxwell field.

An algebraic state, or positive linear functional (PLF), determines a cyclic representation through the Gel'fand--Naimark--Segal (GNS) construction \cite{BratteliRobinson1987}. Therefore, a family of PLFs on a common algebra provides a precise framework for studying how the induced inner products and cyclic representations depend on a regularization parameter.

In the Fock representation, the connection is an operator-valued distribution. The current of a curve, on the other hand, is supported on a line and is not, without regularization, an appropriate test field for the Fock Gaussian functional. A regularization at a length scale \(r\) can be placed either on the loop or on the state. Smearing the loop current with a Gaussian of width \(r\) makes the holonomy expectation values well defined in the Fock representation. Since the smearing is a convolution, the same numbers are obtained by keeping the loop sharp and evaluating its holonomy on the connection coarse-grained at the scale \(r\), which is smooth for every distributional configuration of the field. We adopt the second point of view: the observables are the holonomies of unsmeared loops, and \(r\) labels a family of states on this fixed algebra. The first point of view goes back to Varadarajan \cite{Varadarajan2000FockU1,Varadarajan2001PhotonsFlux}, who introduced the smeared holonomies, the \(r\)-Fock representations and the identification of the smeared and unsmeared holonomy algebras. Velhinho's analysis of the induced measures \cite{Velhinho2002InducedFockMeasures} showed that the measures for different widths are mutually singular, and singular with respect to the Ashtekar--Lewandowski measure. The Gaussian graph covariance also appears in Refs.~\cite{AshtekarLewandowski2001PolymerFock,Thiemann2006Complexifier}. For a circular Maxwell Wilson loop regulated by Gaussian smearing, an exponent proportional to the ratio of radius to width was found in Ref.~\cite{BrzoskaEtAl2005DiffusionWilsonLoops}, and \(r\)-Fock measures have been extended to \(SU(N)\) gauge theories \cite{AssanioussiLewandowski2022rFock}. As far as we are aware, these works do not study the limits \(r\to0\) and \(r\to\infty\) of the family on a fixed algebra. Here we focus on these limits and on the inner products they define. In particular, removing the coarse-graining gives the expected result on each class of observables: the Fock vacuum on smooth smeared fields, and the Ashtekar--Lewandowski state on the holonomies of unsmeared loops.

In this work, we provide a self-contained proof of the estimate necessary to control the currents associated with finite graphs, with bounds that are uniform in \(r\) and independent of the vertex angles. The estimate is related to Strichartz's results on the Fourier asymptotics of regular measures \cite{Strichartz1989BesicovitchWiener,Strichartz1990FourierAsymptotics}, from which we also deduce it. We further characterize the mode of convergence of the states, the two limiting GNS representations, and the dependence of the limits on the smearing function. The analysis is restricted to the kinematics of the configuration algebra and does not establish an equivalence between the representations of the conjugate electric observables.

\section{Classical phase space of gauge theories}

The classical phase space \((\Gamma_\Sigma,\Omega)\) of a gauge theory is described by pairs \((A,E)\) \cite{Corichi1998FockMaxwell}, where \(A\) is a connection on a differentiable orientable manifold \(\Sigma\), and \(E\) is a conjugate density field, typically a vector density of weight one, satisfying the following Poisson bracket structure:

\begin{equation}
\{A^i_a(x),E^b_j(y)\}
=4\pi G\,\delta^i_j\,\delta^b_a\,\delta^{(3)}(x,y)
\end{equation}

where \(i,j\) are Lie algebra indices and \(a,b\) are spatial indices on \(\Sigma\); in what follows we absorb the factor \(4\pi G\) into the normalization of \(E\). The variables \(A_a(x)\) and \(E^a(x)\) are fields on a three-dimensional manifold. We therefore introduce smeared linear observables. Given test forms $w \in \Omega^1(\Sigma, \mathfrak{g})$ and $f \in \Omega^2(\Sigma, \mathfrak{g})$, we define:
\begin{align}
E[w] &:= \int_\Sigma \langle w \wedge E \rangle \qquad
A[f] := \int_\Sigma \langle f \wedge A \rangle
\end{align}
Their Poisson bracket is:
\begin{equation}
\{A[f], E[w]\} = \int_\Sigma \langle f \wedge w \rangle
\label{eq4}
\end{equation}
This relation will be the basis for quantization \cite{Corichi:1997us}. 

\subsection{Weyl algebra: exponentiation of the CCR} 
In canonical quantization, the operators $\hat{A}[f]$ and $\hat{E}[w]$ are unbounded, so their domains require care. We therefore work with their unitary exponentials. For each pair $(f,w)$ we define the Weyl operator:
\begin{equation}
\hat{W}[f,w] := \exp\left[\frac{i}{\hbar}\left(\widehat{A[f]} + \widehat{E[w]}\right)\right]
\label{eq5}
\end{equation}
From (\ref{eq4}) we obtain the canonical commutation relations (CCR) for the generators:
\begin{equation}
[\hat{A}[f], \hat{E}[w]] = i\hbar \int_\Sigma \langle f \wedge w \rangle \;\hat{\mathbb{I}}
\end{equation}
The Weyl operators generate a $C^*$-algebra (Weyl algebra), which encodes the CCR in terms of bounded operators and provides the starting point for the study of quantum representations. Within this algebra, the fundamental observables are recovered as particular cases:
\begin{itemize}
    \item \textbf{Exponentiated electric field flux:}
    \begin{equation}
        \hat{v}[w] := \hat{W}[0,w] = \exp\left(\frac{i}{\hbar}\hat{E}[w]\right)
    \end{equation}
    
    \item \textbf{Holonomy:} For a loop $\alpha \subset \Sigma$, let $f_\alpha$ be the distribution supported on $\alpha$ such that $\hat{A}[f_\alpha] = \oint_\alpha \hat{A}$. In the abelian case, the holonomy corresponds formally to a Weyl operator:
    \begin{equation}
        \hat{h}_\alpha := \hat{W}[f_\alpha,0] = \exp\left( \frac{i}{\hbar}\oint_\alpha \hat{A} \right)\qquad(\text{formal}).
        \label{eq:holonomy}
    \end{equation}
    Since $f_\alpha$ is not a smooth test form, $\hat h_\alpha$ is not an element of the Weyl algebra generated by smooth pairs $(f,w)$, and it is not defined in the Fock representation; this is why a regularization at a scale \(r\) is introduced in Secs.~\ref{subsec:smearing} and~\ref{subsec:states}. For a non-abelian group the holonomy is a path-ordered exponential, which is not of this form.
\end{itemize}

The Weyl multiplication law is
\begin{align} 
\hat{W}[f_1,w_1] \, \hat{W}[f_2,w_2]
&= e^{-\frac{i}{2\hbar}\bigl(\Omega(f_1,w_2)-\Omega(f_2,w_1)\bigr)}\,\nonumber
\\& \times\hat{W}[f_1+f_2, w_1+w_2]
\label{eq:weyl_ccr}
\end{align}
where \(\Omega(f,w):=\int_\Sigma\langle f\wedge w\rangle\) is the symplectic pairing of Eq.~\eqref{eq4}.

\textit{Note on the specialization to \(U(1)\):} The general structure presented in this section includes internal indices and the coupling constant \(4\pi G\), which are relevant for non-abelian gauge theories. In what follows, we restrict our attention to the abelian \(U(1)\) case on \(\mathbb{R}^3\). In this context, the connection is a real one-form, holonomies need no path ordering, and the coupling constant is absorbed into the normalization of the electric field. From now on we set \(\hbar=1\).
\section{Algebra of holonomies \texorpdfstring{\(\overline{\mathcal{HA}}\)}{HA}}

While the previous section introduced the general structure of a gauge theory, from now on we restrict our attention to the abelian case. For the abelian gauge group \(U(1)\), holonomies are ordinary exponentials of line integrals of the connection, and path ordering is unnecessary \cite{baez1994gauge}. The canonical variables are a real connection \(A_a\) on the trivial \(U(1)\) bundle over \(\mathbb{R}^3\) and the electric field \(E^a\), with Poisson bracket
\begin{equation}
\{A_a(x),E^b(y)\}=\delta_a^{\,b}\,\delta^{(3)}(x-y).
\label{eq:bracket_U1}
\end{equation}
This is the bracket on the unreduced phase space. The Gauss constraint \(\partial_aE^a=0\) generates the gauge transformations \(A\mapsto A+d\lambda\), and observables built from closed loops do not see the longitudinal part of \(A\).

From the connection \(A\), the holonomy associated with a closed piecewise-analytic loop \(\alpha\subset\mathbb{R}^3\) is defined as
\begin{equation}
h_\alpha[A]
:=\exp\left(i\oint_\alpha A\right).
\end{equation}
This holonomy represents parallel transport around \(\alpha\) \cite{Nakahara:2003nw}. It is gauge invariant and defines a cylindrical function on the space of connections \cite{AshtekarIsham1992HolonomyAlgebras,AshtekarLewandowski1994Holonomy}. Finite linear combinations of holonomies form a unital abelian \(*\)-algebra \(\cH\cA\), whose completion in the supremum norm is the holonomy \(C^*\)-algebra \(\overline{\cH\cA}\) \cite{AshtekarIsham1992HolonomyAlgebras}. Its spectrum is the compact Hausdorff space \(\AG\) of generalized connections modulo gauge transformations \cite{AshtekarIsham1992HolonomyAlgebras,AshtekarLewandowski1994Holonomy}. In the abelian case \(\AG=\mathrm{Hom}(\mathfrak{G},U(1))\), with the topology of pointwise convergence, where \(\mathfrak{G}\) is the group of reduced closed currents (Secs.~\ref{subsec:smearing} and~\ref{subsec:grafos}). This algebra serves as the starting point for canonical quantization in loop-type formulations \cite{LQG}. The fluxes act on \(\overline{\cH\cA}\) as derivations. Holonomies and fluxes together do not generate a \(C^*\)-algebra, because the fluxes are unbounded, and we restrict the comparison of states to \(\overline{\cH\cA}\).

\section{Holonomies of unsmeared loops and the states \texorpdfstring{\(\omega_r\)}{omega\_r}}

\subsection{Loop form factors and the reference state}
\label{subsec:familia_omega}

We denote the classical holonomy algebra by \(\cH\cA\). Its generators, the holonomies of unsmeared loops, are the observables throughout this paper; the Gaussian smearing introduced below is used to define states on them. The construction starts from the holonomy associated with a closed loop \(\alpha\subset\mathbb{R}^3\),
\begin{equation}
H_\alpha(A):=
\exp\left[
i\int_{\mathbb{R}^3}d^3x\,
X_\alpha^a(x)A_a(x)
\right],
\label{eq:holonomy_unsmoothed}
\end{equation}
where \(A_a(x)\) is the connection field and \(X_\alpha^a(x)\) is the loop form factor. The latter can be written as
\begin{equation}
X_\alpha^a(x)
=
\oint_\alpha ds\,
\dot{\alpha}^a(s)\,
\delta^{(3)}\bigl(x-\alpha(s)\bigr).
\label{eq:form_factor_unsmoothed}
\end{equation}
The form factor represents the loop as a vector-valued distribution supported on the curve, with orientation determined by its tangent vector. In the literature on the Fock representation, for example, in Varadarajan's treatment, this object is usually denoted by \(X_\alpha^a\); we retain the notation \(X_\alpha^a\) for the form factor and also write \(J^a\) when emphasizing its interpretation as a current.

Before constructing the Fock-induced family of states \(\omega_r\) on \(\overline{\cH\cA}\), we recall the reference state. The Ashtekar--Lewandowski state, which gives rise to loop quantization, is defined on the holonomy characters by
\begin{equation}
\omega_{\AL}(H_J) =
\begin{cases}
    1, & \text{if } J= \textbf{0}, \\[4pt]
    0, & \text{if } J \neq \textbf{0},
\end{cases}
\label{eq:omega_0}
\end{equation}
where \(\textbf{0}\) denotes the null or trivial reduced current. Equivalently, \(\omega_\AL(F)=\int F\,d\mu_\AL\) for \(F\in\overline{\cH\cA}\), where \(\mu_\AL\) is the Haar measure on \(\AG\) \cite{AshtekarLewandowski1994Holonomy}. In the GNS representation of this state, distinct holonomy characters are orthonormal.

The family \(\omega_r\) is defined in Sec.~\ref{subsec:states} directly on the holonomies of unsmeared loops, by averaging them over the Fock vacuum coarse-grained at the scale \(r\). Its limits \(r\to0\) and \(r\to\infty\) are taken in the weak-\(*\) topology of the state space of \(\overline{\cH\cA}\), that is, on each fixed algebra element. They are established in Secs.~\ref{sec:smallwidth} and~\ref{sec:largewidth}, and the mode of convergence is made precise in Proposition~\ref{prop:convergence}.

\subsection{Smearing and interpretation in terms of currents}
\label{subsec:smearing}

The form factor has a direct physical interpretation as a spatial current associated with the loop. Indeed, expression \eqref{eq:form_factor_unsmoothed} has the structure of a filamentary current: it is concentrated on the curve and its direction is determined by the tangent $\dot{\alpha}^a(s)$. To regularize this distribution, we replace the Dirac delta with a Gaussian of width $r$,
\begin{equation}
f_r(x):=
\frac{1}{(2\pi r^2)^{3/2}}
\exp\left(-\frac{\|x\|^2}{2r^2}\right).
\label{eq:gaussian_smearing}
\end{equation}
The smeared form factor is defined by
\begin{equation}
X_{\alpha_r}^a(x):=
\oint_\alpha ds\,
f_r\bigl(\alpha(s)-x\bigr)\,
\dot{\alpha}^a(s).
\label{eq:form_factor_smoothed}
\end{equation}
Thus, instead of an infinitely concentrated current on the loop, we obtain a spatial distribution extended around it. The parameter $r$ determines the smearing scale: the larger $r$ is, the more extended the current becomes; when $r$ decreases, the distribution progressively concentrates around the original curve.

In what follows we denote by \(J^a_\alpha:=X^a_\alpha\) the current of a closed curve \(\alpha\), Eq.~\eqref{eq:form_factor_unsmoothed}, and by \(J^a_{\alpha,r}:=X^a_{\alpha_r}\) its smeared version, Eq.~\eqref{eq:form_factor_smoothed}. For a collection of loops, \(J\) is the sum of their currents, and \(H_J\) and \(H_{J,r}\) are the corresponding holonomies. This notation emphasizes the interpretation of the same distribution as a current and facilitates its analysis in Fourier space.

The relation between the smeared and unsmeared form factors is particularly simple in Fourier space. With the convention
\begin{equation}
\begin{aligned}
\widetilde J(\mathbf k)&=\int d^3x\,e^{-i\mathbf k\cdot x}J(x),\\
J(x)&=\frac{1}{(2\pi)^3}\int d^3k\,e^{i\mathbf k\cdot x}\widetilde J(\mathbf k),
\end{aligned}
\label{eq:fourier_conv}
\end{equation}
we have
\begin{equation}
\widetilde X_{\alpha_r}^a(\mathbf k)
=
e^{-r^2k^2/2}\widetilde X_\alpha^a(\mathbf k),
\label{eq:form_factor_fourier}
\end{equation}
where $k=|\mathbf{k}|$. Therefore, the smearing introduces an exponential damping of the high-momentum components. The smeared holonomy is then defined as
\begin{equation}
\begin{aligned}
H_{\alpha_r}(A)
&:=
\exp\left[
i\int_{\mathbb{R}^3}d^3x\,
X_{\alpha_r}^a(x)A_a(x)
\right]\\
&=
\exp\left[
\frac{i}{(2\pi)^3}\int_{\mathbb{R}^3}d^3k\,
\widetilde X_{\alpha_r}^a(-\mathbf k)\widetilde A_a(\mathbf k)
\right],
\end{aligned}
\label{eq:holonomy_smoothed}
\end{equation}
where we have used Eq.~\eqref{eq:fourier_conv} in the second equality. These smeared holonomies generate a \(C^*\)-algebra \(\overline{\cH\cA}_r\).

Let \(\mathfrak{G}\) denote the abelian group of reduced closed currents (Sec.~\ref{subsec:grafos}), with addition as its group operation, and let \(\mathfrak{G}_r := \{J_r \mid J \in \mathfrak{G}\}\) denote the group of Gaussian-smeared currents. For each fixed \(r>0\), the Gaussian smearing map \(S_r: \mathfrak{G} \to \mathfrak{G}_r\), defined by \(S_r(J) = J_r\), is an additive bijection. Injectivity follows from the fact that the Fourier multiplier of the Gaussian convolution, \(\widetilde{J_r}(\mathbf k) = e^{-r^2|\mathbf k|^2/2}\widetilde{J}(\mathbf k)\), vanishes nowhere.

The completed holonomy algebra \(\overline{\cH\cA}\) is the group \(C^*\)-algebra \(C^*(\mathfrak{G}_d)\) of the discrete abelian group \(\mathfrak{G}\), with the holonomies \(H_J\) as its canonical unitary generators; equivalently, \(C^*(\mathfrak{G}_d)\cong C(\AG)\). Varadarajan showed that the correspondence \(H_J\mapsto H_{J,r}\) extends to an isomorphism of the completed algebras \cite{Varadarajan2000FockU1}. In the present language, \(\overline{\cH\cA}_r = C^*(\mathfrak{G}_{r,d})\), and the universal property of the group \(C^*\)-algebra extends the bijection \(S_r\) to an isometric \(*\)-isomorphism
\begin{equation}
I_r:\overline{\cH\cA}\longrightarrow\overline{\cH\cA}_r,\qquad I_r(H_J)=H_{J,r},
\label{eq:Ir}
\end{equation}
where \(H_{J,r}\) is the smeared holonomy~\eqref{eq:holonomy_smoothed} of the current \(J\). Consequently, each smeared holonomy can be identified with an element of the fixed algebra \(\overline{\cH\cA}\), and all comparisons at different widths are made on this common algebra. In this identification, used by Varadarajan, the regularization is carried by the observables. In Sec.~\ref{subsec:states} we use an equivalent formulation that does not need it: the observables are the unsmeared holonomies \(H_J\), and the regularization is carried by the state.

% loops, and the width is carried by the state (the coarse-grained Fock
% vacuum). This subsection absorbs the former Secs. IV C (smearing and the
% AL state) and IV D (smeared currents and Fock algebraic state); the
% former Eqs. (13)-(17) of the draft of 3 November reappear as checks (iii)
% and (iv) below.
\subsection{The states \texorpdfstring{\(\omega_r\)}{omega\_r} on unsmeared loops}
\label{subsec:states}

The smeared holonomies of Sec.~\ref{subsec:smearing} are one way of making loop observables compatible with the Fock vacuum. In this section we use an equivalent formulation in which the loops are not smeared at all. The width \(r\) is carried by the state, and \(\omega_r\) is defined directly on the holonomies \(H_J\) of unsmeared loops, which generate the fixed algebra \(\overline{\cH\cA}\). We then check that this definition reproduces the expected results.

\textbf{Smearing the state instead of the loop.} The smeared form factor~\eqref{eq:form_factor_smoothed} is the convolution of the loop current with \(f_r\). Its pairing with a connection is therefore the pairing of the unsmeared current with a coarse-grained connection:
\begin{equation}
\begin{aligned}
\int d^3x\,J^a_{\alpha,r}(x)A_a(x)&=\oint_\alpha ds\,\dot\alpha^a(s)\,A^{(r)}_a\bigl(\alpha(s)\bigr),\\
A^{(r)}_a(x)&:=\int d^3y\,f_r(x-y)\,A_a(y).
\end{aligned}
\label{eq:transfer}
\end{equation}
Here \(A^{(r)}=f_r*A\) is the connection averaged over a region of size \(r\). Hence
\begin{equation}
H_{J,r}(A)=H_J\bigl(A^{(r)}\bigr):
\label{eq:transfer_hol}
\end{equation}
the smeared holonomy of \(\alpha\), evaluated on \(A\), is the holonomy of the sharp loop \(\alpha\), evaluated on the coarse-grained connection. The right-hand side makes sense far beyond smooth connections. If \(\phi\) is a tempered distribution, then \(f_r*\phi\) is a smooth function of polynomial growth, \(\oint_\alpha f_r*\phi\) is an ordinary line integral, and Eq.~\eqref{eq:transfer} holds with its left-hand side read as \(\phi(J_{\alpha,r})\). Coarse-graining at a scale \(r>0\) thus turns every distributional configuration of the field into a smooth connection, on which the holonomies of unsmeared loops are defined.

\textbf{States from measures on connections.} Let \(\nu\) be a probability measure on a space of connections, possibly distributional, which we call the seed. Coarse-graining defines the map
\begin{equation}
\Theta_r(\phi)(J):=H_J\bigl(f_r*\phi\bigr)=e^{\,i\phi(J_r)},
\label{eq:Theta}
\end{equation}
which assigns to each configuration \(\phi\) the holonomies of the smooth connection \(f_r*\phi\). Since \(J\mapsto J_r\) is additive, \(\Theta_r(\phi)\) is a homomorphism \(\mathfrak{G}\to U(1)\), that is, a point of \(\AG\). When \(\Theta_r\) is measurable, the push-forward \(\mu^\nu_r:=(\Theta_r)_*\nu\) is a probability measure on \(\AG\), and
\begin{equation}
\omega^\nu_r(H_J):=\int_{\AG}H_J\,d\mu^\nu_r=\int H_J\bigl(f_r*\phi\bigr)\,d\nu(\phi)
\label{eq:omega_nu}
\end{equation}
defines a state on \(\overline{\cH\cA}\). The observable is the holonomy of the unsmeared loop, the same for every \(r\); the width enters only through the measure. Positivity, normalization and boundedness are automatic, since \(\omega^\nu_r\) is integration against a probability measure on the spectrum \(\AG\) of \(\overline{\cH\cA}\).

\textbf{The Fock seed and the definition of \(\omega_r\).} The seed of interest is the vacuum of the free Maxwell field with Hamiltonian \(H=\frac12\int(E^2+B^2)\,d^3x\), restricted to the transverse degrees of freedom. For a real transverse Schwartz test field \(f\), the equal-time variance and the characteristic functional of this vacuum are
\begin{equation}
\begin{aligned}
\omega_F\bigl(A(f)^2\bigr)&=\frac12\int\frac{d^3k}{(2\pi)^3|\mathbf k|}\,|\widetilde f(\mathbf k)|^2,\\
\omega_F\bigl(e^{iA(f)}\bigr)&=\exp\Bigl[-\frac14\int\frac{d^3k}{(2\pi)^3|\mathbf k|}\,|\widetilde f(\mathbf k)|^2\Bigr].
\end{aligned}
\label{eq:vacuum}
\end{equation}
Let \(\mathcal{S}'_T\) be the space of real, transverse, vector-valued tempered distributions on \(\mathbb{R}^3\), with the weak topology. By the Bochner--Minlos theorem, the characteristic functional~\eqref{eq:vacuum} defines a Radon probability measure \(\mu_F\) on \(\mathcal{S}'_T\), with \(\int e^{i\phi(f)}\,d\mu_F(\phi)=\omega_F(e^{iA(f)})\). Minlos's theorem applies because the right-hand side is continuous on Schwartz space, \(1/|\mathbf k|\) being locally integrable in three dimensions. The configurations of \(\mu_F\) are distributions, on which the holonomy of an unsmeared loop is not defined. After coarse-graining they are smooth: the image \(\nu_r\) of \(\mu_F\) under \(\phi\mapsto f_r*\phi\) is a centered Gaussian measure on smooth transverse connections, with
\begin{equation}
\int e^{iA(f)}\,d\nu_r(A)=\exp\Bigl[-\frac14\int\frac{d^3k}{(2\pi)^3|\mathbf k|}\,e^{-r^2|\mathbf k|^2}\,|\widetilde f(\mathbf k)|^2\Bigr].
\label{eq:nu_r}
\end{equation}
This is the Fock vacuum with its modes of wave number \(|\mathbf k|\gtrsim1/r\) suppressed. We define \(\omega_r\) as the expectation value of the holonomy of an unsmeared loop in this coarse-grained vacuum,
\begin{equation}
\omega_r(H_\alpha):=\int d\nu_r(A)\,\exp\Bigl(i\oint_\alpha A\Bigr),
\label{eq:omega_r_def}
\end{equation}
and, for a current \(J\), \(\omega_r(H_J):=\int H_J\,d\nu_r\). In the notation of Eq.~\eqref{eq:omega_nu}, \(\omega_r=\omega^{\mu_F}_r\).

The integral is Gaussian. By Eq.~\eqref{eq:transfer}, \(\oint_\alpha A=\phi(J_{\alpha,r})\) for \(A=f_r*\phi\), and \(J_{\alpha,r}\) is a real transverse Schwartz field. The phase \(\oint_\alpha A\) is therefore a centered Gaussian variable under \(\nu_r\), with variance
\begin{equation}
\int d\nu_r(A)\Bigl(\oint_\alpha A\Bigr)^2=\frac12\int\frac{d^3k}{(2\pi)^3|\mathbf k|}\,e^{-r^2|\mathbf k|^2}\,\bigl|\widetilde J_\alpha(\mathbf k)\bigr|^2,
\label{eq:variance}
\end{equation}
where we used \(\widetilde J_{\alpha,r}(\mathbf k)=e^{-r^2|\mathbf k|^2/2}\widetilde J_\alpha(\mathbf k)\), Eq.~\eqref{eq:form_factor_fourier}. We define the quadratic form
\begin{equation}
Q_r(J):=
\int_{\mathbb{R}^3}
\frac{d^3k}{|\mathbf{k}|}\,
e^{-r^2|\mathbf{k}|^2}
\widetilde{J}^{\,a}(-\mathbf{k})
\widetilde{J}_a(\mathbf{k}),
\label{eq:Qr_fourier}
\end{equation}
where \(\widetilde{J}^{\,a}(\mathbf{k})\) is the Fourier transform of the current. For a real current, \(\widetilde J^{\,a}(-\mathbf k)=\overline{\widetilde J^{\,a}(\mathbf k)}\), so the integrand is \(e^{-r^2|\mathbf k|^2}|\widetilde J(\mathbf k)|^2/|\mathbf k|\ge0\). For closed currents, \(\widetilde J(\mathbf k)\) is purely transverse, \(\mathbf k\cdot\widetilde J(\mathbf k)=0\), so no transverse projector is needed. The variance~\eqref{eq:variance} equals \(2C\,Q_r(J_\alpha)\), with
\begin{equation}
C=\frac{1}{4(2\pi)^3},
\label{eq:C}
\end{equation}
and therefore
\begin{equation}
\omega_r(H_J)=e^{-C\,Q_r(J)}.
\label{eq:omega_r}
\end{equation}
A different normalization of the field covariance changes \(C\), but not the limits. The explicit form of \(Q_r\) separates the dependence of the state on the loop geometry from the Gaussian structure of the vacuum.

The measure of the state~\eqref{eq:omega_r} on \(\AG\) is the push-forward \(\mu_r:=(\Theta_r)_*\mu_F\) \cite{Velhinho2002InducedFockMeasures}. Each coordinate \(\phi\mapsto e^{i\phi(J_r)}\) of the map~\eqref{eq:Theta} is continuous on \(\mathcal{S}'_T\), so \(\Theta_r\) is continuous into the product topology of \(\AG\), and in particular Borel measurable. Then
\begin{equation}
\int H_J\,d\mu_r=\int e^{\,i\phi(J_r)}\,d\mu_F(\phi)=e^{-CQ_r(J)}=\omega_r(H_J),
\label{eq:mu_r}
\end{equation}
and, by uniqueness in the Riesz--Markov theorem, \(\mu_r\) is the measure of \(\omega_r\). It is the distribution of the holonomies of the smooth connections of \(\nu_r\).

\textbf{What is recovered.} We now check that this definition reproduces the expected results.

\textit{(i) Smeared loops in the Fock vacuum.} By Eq.~\eqref{eq:transfer_hol}, \(\omega_r(H_J)\) is the Fock vacuum expectation value \(\langle0_F|\widehat H_{J,r}|0_F\rangle\) of the smeared holonomy~\eqref{eq:holonomy_smoothed}. In terms of the isomorphism~\eqref{eq:Ir},
\begin{equation}
\omega_r=\omega_F\circ I_r .
\label{eq:omega_r_Ir}
\end{equation}
Smearing the loop and smearing the state give the same family. In particular, the states on unsmeared loops reproduce the vacuum expectation values of Varadarajan's smeared holonomies \cite{Varadarajan2000FockU1}.

\textit{(ii) Smooth observables: the Fock vacuum.} For every real transverse Schwartz field \(f\), the integrand in Eq.~\eqref{eq:nu_r} is dominated by \(|\widetilde f(\mathbf k)|^2/|\mathbf k|\), which is integrable. Dominated convergence gives
\begin{equation}
\lim_{r\to0}\int e^{iA(f)}\,d\nu_r(A)=\omega_F\bigl(e^{iA(f)}\bigr).
\label{eq:nu_r_limit}
\end{equation}
On the observables of the Fock representation the coarse-graining can be removed, and the Fock vacuum is recovered, as expected of a regularization.

\textit{(iii) Ensembles of continuous connections.} The coarse-graining can also be removed for unsmeared loops when the seed consists of continuous connections. For a smooth connection \(A\) that decays rapidly at infinity, the two holonomies differ by a phase. With the Fourier convention~\eqref{eq:fourier_conv},
\begin{equation}
\begin{aligned}
H_{\alpha_r}(A)&=H_\alpha(A)\,\exp\Bigl[\frac{i}{(2\pi)^3}\int d^3k\,\chi_\alpha(\mathbf k,r)\Bigr],\\
\chi_\alpha(\mathbf k,r)&=\bigl(e^{-r^2|\mathbf k|^2/2}-1\bigr)\,\widetilde X^a_\alpha(-\mathbf k)\,\widetilde A_a(\mathbf k).
\end{aligned}
\label{eq:eta_phase}
\end{equation}
As \(r\to0\), \(\chi_\alpha(\mathbf k,r)\to0\) for every \(\mathbf k\), and \(|\chi_\alpha(\mathbf k,r)|\le\ell(\alpha)\,|\widetilde A(\mathbf k)|\), where \(\ell(\alpha)\) is the length of \(\alpha\); since \(\widetilde A\) is integrable, dominated convergence gives \(H_{\alpha_r}(A)\to H_\alpha(A)\). The same holds for every continuous connection, because \(f_r*A\to A\) uniformly on compact sets, so that \(\oint_\alpha A^{(r)}\to\oint_\alpha A\) in Eq.~\eqref{eq:transfer}. Consequently, for any probability measure \(\nu\) concentrated on continuous connections, a second application of dominated convergence, with \(|H_{J,r}|=1\), gives
\begin{equation}
\lim_{r\to0}\omega^\nu_r(H_J)=\lim_{r\to0}\int H_{J,r}\,d\nu=\int H_J\,d\nu .
\label{eq:classical_limit}
\end{equation}
The convergence is pointwise, not uniform. Since \(J_r-J\neq0\), the linear functional \(A\mapsto\int(J_r-J)\cdot A\,d^3x\) takes every real value, so that \(\sup_A|H_{J,r}(A)-H_J(A)|=2\) for every \(r>0\). The smeared holonomies therefore do not converge to the unsmeared ones in the \(C^*\)-norm. This is why the comparison at different widths is made through states on the fixed algebra, rather than through a limit of algebra elements.

\textit{(iv) The Ashtekar--Lewandowski seed.} The Ashtekar--Lewandowski measure lives on generalized connections, which have no Fourier modes and cannot be convolved; coarse-graining acts on them only through the smearing of the currents. The smeared algebra \(\overline{\cH\cA}_r=C^*(\mathfrak{G}_{r,d})\) carries its own Ashtekar--Lewandowski (Haar) state,
\begin{equation}
\omega^{(r)}_{\AL}(H_{J,r})=\int d\mu^{(r)}_{\AL}\,H_{J,r}=
\begin{cases}
1, & J_r=0,\\
0, & J_r\neq0,
\end{cases}
\label{eq:AL_smeared}
\end{equation}
where \(\mu^{(r)}_\AL\) is the Haar measure on the compact group \(\overline{\mathcal{A}/\mathcal{G}}_r=\mathrm{Hom}(\mathfrak{G}_r,U(1))\). Since \(S_r\) is a group isomorphism, \(J_r=0\) if and only if \(J=0\), and therefore
\begin{equation}
\omega^{(r)}_\AL\circ I_r=\omega_\AL\qquad\text{for every } r>0 .
\label{eq:AL_invariant}
\end{equation}
In terms of measures, the dual map \(\Theta^\AL_r:\overline{\mathcal{A}/\mathcal{G}}_r\to\AG\), \(\Theta^\AL_r(A)=A\circ S_r\), is a continuous isomorphism of compact groups. It therefore carries the Haar measure to the Haar measure, \((\Theta^\AL_r)_*\mu^{(r)}_\AL=\mu_\AL\). The Ashtekar--Lewandowski state carries no length scale, and the coarse-graining is invisible to it: with the Ashtekar--Lewandowski measure as seed, the family is constant in \(r\). In the family \(\omega_r\), the dependence on \(r\) comes entirely from the Fock covariance.

\textit{(v) Unsmeared loops in the Fock vacuum.} For the Fock seed, check~(iii) does not apply. By Eq.~\eqref{eq:nu_r_limit}, \(\nu_r\) approaches the Fock measure \(\mu_F\), which is concentrated on distributions, and the variance~\eqref{eq:variance} of the holonomy phase of a sharp loop diverges: by Theorem~\ref{thm:uv} below, \(2C\,Q_r(J)=\Ltwo(J)/(8\sqrt{\pi}\,r)+o(r^{-1})\). Hence \(\omega_r(H_J)\to0\) for every nonzero reduced current, and the zero-width limit on unsmeared loops is the Ashtekar--Lewandowski state (Sec.~\ref{sec:smallwidth}). Checks~(ii) and~(v) fit together as follows.

\begin{proposition}[Zero-width limit on smooth fields and unsmeared loops]\label{prop:joint}
Let \(f\) be a real transverse Schwartz field and \(J\) a reduced current as in Theorem~\ref{thm:uv}. Then
\begin{equation}
\lim_{r\downarrow0}\int e^{iA(f)}\,H_J(A)\,d\nu_r(A)=\omega_F\bigl(e^{iA(f)}\bigr)\,\omega_\AL(H_J).
\label{eq:joint}
\end{equation}
\end{proposition}
\begin{proof}
For \(A=f_r*\phi\), \(A(f)+\oint_JA=\phi\bigl(f_r*(f+J)\bigr)\), so the integral equals \(\exp\bigl(-C\|f+J\|_r^2\bigr)\), with \(\|g\|_r^2:=\int d^3k\,e^{-r^2|\mathbf k|^2}|\widetilde g(\mathbf k)|^2/|\mathbf k|\). For \(J=0\) the claim is Eq.~\eqref{eq:nu_r_limit}. For \(J\neq0\), \(\|f\|_r\le\|f\|_0<\infty\), whereas \(\|J\|_r^2=Q_r(J)\to\infty\) by Theorem~\ref{thm:uv}. The triangle inequality gives \(\|f+J\|_r\ge\|J\|_r-\|f\|_0\to\infty\), and the integral tends to zero.
\end{proof}

Applied to smooth fields and to sharp loops at once, the coarse-grained vacuum thus tends to the product of the Fock vacuum on the former and the Ashtekar--Lewandowski state on the latter. Removing the coarse-graining recovers, on each class of observables, the state expected from the corresponding quantization: the Fock vacuum for the smeared fields, which are Fock observables, and the Ashtekar--Lewandowski state for the holonomies of unsmeared loops, which are not.

The situations (iii)--(v) are distinct. For ensembles of continuous connections, the coarse-graining can be removed and the holonomies are recovered. With the Ashtekar--Lewandowski measure as seed, nothing depends on \(r\); moreover, the classical configuration space is contained in a set of zero Ashtekar--Lewandowski measure \cite{MarolfMourao1995Support}. In the Fock vacuum, whose fluctuations of the holonomy phases of sharp loops diverge as \(r\to0\), removing the coarse-graining leads to the Ashtekar--Lewandowski state.

\subsection{Spatial interaction kernel and the Dawson function}

To study the dependence of \eqref{eq:Qr_fourier} on the smearing parameter \(r\), it is convenient to express this quantity directly in terms of the points of the curve. The Fourier transform of the current allows writing
\begin{equation}
\widetilde J_\alpha^a(\mathbf k) =\oint_\alpha ds\, \dot\alpha^a(s)\,e^{-i\mathbf k\cdot\alpha(s)}.
\label{eq:tildeJ}
\end{equation}
Substituting \eqref{eq:tildeJ} into \eqref{eq:Qr_fourier} and interchanging the order of integration, we obtain
\begin{equation}
\begin{aligned}
Q_r(J_\alpha) ={}&\oint ds\oint dt\, \dot\alpha^a(s)\dot\alpha_a(t)\\
&\times\int_{\mathbb R^3} \frac{d^3k}{|\mathbf k|}\, e^{-r^2|\mathbf k|^2}\, e^{-i\mathbf k\cdot[\alpha(s)-\alpha(t)]}.
\end{aligned}
\label{eq:Qr_doble}
\end{equation}
We define the distance between two points of the loop by
\begin{equation}
\rho(s,t):=|\alpha(s)-\alpha(t)|.
\label{eq:rho}
\end{equation}
The integral in momentum space depends on \(s,t\) only through this distance. Choosing the polar axis in the direction of \(\alpha(s)-\alpha(t)\) and performing the angular integration, we obtain, for \(\rho>0\),
\begin{align}
\int_{\mathbb R^3} \frac{d^3k}{|\mathbf k|}\, e^{-r^2|\mathbf k|^2}\, e^{-i\mathbf k\cdot[\alpha(s)-\alpha(t)]} \nonumber \\ 
= \frac{4\pi}{\rho} \int_0^\infty e^{-r^2k^2}\sin(k\rho)\,dk.
\label{eq:integral_angular}
\end{align}
We introduce the Dawson function,
\begin{equation}
D(x):=e^{-x^2}\int_0^x e^{u^2}\,du.
\label{eq:Dawson_def}
\end{equation}
Using the sine-integral representation of \(D\) and a change of variables, we obtain
\begin{equation}
\int_0^\infty e^{-r^2k^2} \sin(k\rho)\,dk = \frac1r\,D\!\left(\frac{\rho}{2r}\right).
\label{eq:integral_seno}
\end{equation}
Consequently, the quadratic form takes the compact form
\begin{equation}
\boxed{
Q_r(J_\alpha) =\oint ds\oint dt\, \dot\alpha^a(s)\dot\alpha_a(t)\, \frac{4\pi}{r\rho}\, D\!\left(\frac{\rho}{2r}\right), \qquad \rho \geq 0.
}
\label{eq:Qr_Dawson}
\end{equation}
Equation~\eqref{eq:Qr_Dawson} displays the loop geometry through the tangent scalar products and the separation \(\rho(s,t)\). Its dependence on \(r\) appears both in the prefactor \(1/r\) and in the argument \(\rho/(2r)\) of the Dawson function.

\subsection{Asymptotic behavior of the Dawson function}
\label{sec:regimes}

The analysis of the width limits reduces to the behavior of \eqref{eq:Qr_Dawson} in the two regimes of the argument of the Dawson function. For \(x>0\) we have the expansions (Appendix~\ref{ap:Dawson})
\begin{equation}
\begin{aligned}
D(x)&= x-\tfrac23x^3+O(x^5) &&(x\to 0),\\
D(x)&= \frac{1}{2x}+\frac{1}{4x^3}+O(x^{-5}) &&(x\to \infty).
\end{aligned}
\label{eq:Dawson_asint}
\end{equation}
In terms of the argument \(\rho/2r\), these two regimes correspond to
\begin{itemize}
\item[(a)] \(\rho/2r\to\infty\), i.e., \(r\to0\) with \(\rho>0\) fixed, and
\item[(b)] \(\rho/2r\to0\), i.e., \(r\to\infty\) with \(\rho\) fixed.
\end{itemize}
Writing Eq.~\eqref{eq:Qr_Dawson} as \(Q_r(J_\alpha)=\oint ds\oint dt\,\dot\alpha^a(s)\dot\alpha_a(t)\,K_r(\rho)\), with \(K_r(\rho)=\frac{4\pi}{r\rho}D\bigl(\frac{\rho}{2r}\bigr)\) and \(K_r(0)=2\pi/r^2\) by continuity, the expansions~\eqref{eq:Dawson_asint} give
\begin{equation}
\begin{split}
K_r(\rho)&=\frac{2\pi}{r^2}-\frac{\pi\rho^2}{3r^4}+O\Bigl(\frac{\rho^4}{r^6}\Bigr)\qquad(\rho\ll r),\\
K_r(\rho)&=\frac{4\pi}{\rho^2}+\frac{8\pi r^2}{\rho^4}+O\Bigl(\frac{r^4}{\rho^6}\Bigr)\qquad(\rho\gg r).
\end{split}
\label{eq:Kregimes}
\end{equation}
In regime (b) the first expansion is uniform on a fixed compact loop. The leading term of \(Q_r\) is then \((2\pi/r^2)\bigl|\oint\dot\alpha\,ds\bigr|^2\), which vanishes for a closed loop; the large-width behavior is analyzed in Sec.~\ref{sec:largewidth}.

In regime (a), by contrast, the second expansion cannot be substituted pointwise into Eq.~\eqref{eq:Qr_Dawson}. Near the diagonal \(s=t\) the argument \(\rho/2r\) is small for every \(r\), and \(\iint\rho^{-2}\,ds\,dt\) diverges there. The region \(\rho\lesssim r\) has area of order \(l\,r\) in the \((s,t)\) plane, while the kernel there is of order \(r^{-2}\). This region therefore produces the leading term, of order \(r^{-1}\); logarithms appear only at the next order. The small-width behavior is established in Theorem~\ref{thm:uv}.

\subsection{Currents on finite graphs}
\label{subsec:grafos}

The previous analysis, formulated for a single loop, extends to a current supported on a finite graph. A loop that self-intersects or shares segments with other loops is described by a current
\begin{equation}
J^a(x)=\sum_{e} n_e\int_{I_e} ds\, \dot e^a(s)\, \delta^{(3)}(x-e(s)),
\label{eq:J_grafo}
\end{equation}
where \(e\) runs over the edges of the graph, \(I_e\) is the parameter interval of each edge, \(n_e\in\mathbb Z\) is the integer multiplicity assigned to edge \(e\), and \(e(s)\) is its arclength parametrization, with \(I_e=[0,l_e]\). Coincident segments are combined with their net multiplicities before writing the sum, and edges of zero multiplicity are removed; we call the result a reduced current. Substituting \eqref{eq:J_grafo} into \eqref{eq:Qr_fourier} gives the decomposition
\begin{equation}
Q_r(J)=\sum_{e,e'} n_e n_{e'}\, Q_r^{e,e'}(J),
\label{eq:Qr_descomp}
\end{equation}
with
\begin{align}
Q_r^{e,e'}(J) = \frac{4\pi}{r} \int_0^{l_e} ds \int_0^{l_{e'}} dt\, \frac{\dot e(s)\cdot \dot e'(t)}{|e(s) - e'(t)|}\,\nonumber \\ \times D\!\left[ \frac{|e(s) - e'(t)|}{2r} \right],
\label{eq:Qr_ee}
\end{align}
where \(l_e\) is the length of edge \(e\).

For straight edges, and as a local description near a vertex, we write
\begin{equation}
e(s)=u_0+s\,u,\qquad |u|=1,
\label{eq:param_recta}
\end{equation}
where \(u_0\) is the vertex and \(u=\dot e(0)\) is the unit tangent vector. This parametrization is exact for straight edges. It is not used at large width, where the whole edge contributes (Sec.~\ref{sec:largewidth}). For two straight edges leaving a common vertex,
\begin{align}
Q_r^{e,e'}(J) = \frac{4\pi}{r} \int_0^{l_e} ds \int_0^{l_{e'}} dt\, \frac{u\cdot u'}{|s\,u - t\,u'|}\,\nonumber \\ \times D\!\left[ \frac{|s\,u - t\,u'|}{2r} \right],
\label{eq:Qr_ee_param}
\end{align}
where \(u\) and \(u'\) are the unit tangent vectors to edges \(e\) and \(e'\), respectively. Denoting \(\rho(s,t)=|s\,u-t\,u'|\) and \(\cos\theta=u\cdot u'\), with \(\theta\in(0,\pi]\) the angle between the two edges, Eq.~\eqref{eq:Qr_ee_param} is rewritten as
\begin{align}
Q_r^{e,e'}(J) = \frac{4\pi \cos\theta}{r} \int_0^{l_e} ds \int_0^{l_{e'}} dt\, \frac{1}{\rho(s,t)} D\!\left[ \frac{\rho(s,t)}{2r} \right].
\label{eq:Qr_ee_param2}
\end{align}

The structure of \eqref{eq:Qr_descomp} suggests separating the sum into three types of contributions:
\begin{itemize}
\item the \emph{self-interaction} of an edge with itself, \(e=e'\);
\item the \emph{vertex interaction} between two distinct edges that share an endpoint;
\item the \emph{interaction} between distinct edges whose images are separated by a positive distance.
\end{itemize}
As \(r\to0\) only the self-interaction contributes at order \(r^{-1}\). Vertices, including tangential contacts, affect only lower orders, and edges at a positive distance give bounded contributions. The large-width behavior is governed by the magnetic moment of the current. We now state both limits; the proofs are in Appendix~\ref{ap:proofs}.

\subsection{Small width: the Ashtekar--Lewandowski limit}
\label{sec:smallwidth}

Let $J$ be a reduced graph current~\eqref{eq:J_grafo} with regular $C^1$ edges; arbitrary vertex angles and tangential contacts are allowed. Put
\begin{equation}
\Ltwo(J)=\sum_e n_e^2\,l_e,\qquad \Lambda=2\pi^{5/2}.
\label{eq:L2}
\end{equation}
\begin{theorem}\label{thm:uv}
As $r\downarrow0$,
\begin{equation}
Q_r(J)=\frac{\Lambda}{r}\,\Ltwo(J)+o(r^{-1}).
\label{eq:uv}
\end{equation}
\end{theorem}

\begin{remark}
Theorem~\ref{thm:uv} requires only \(C^1\) edges; the chord constant \(\eta\) of Lemma~\ref{lem:short} then exists by compactness. If, in addition, the tangent vector is Lipschitz, Lemma~\ref{lem:short} gives \(\eta\) explicitly in terms of the edge length, a curvature bound and a self-distance, so that the bound~\eqref{eq:edelta} on the vertex neighborhoods is explicit in these data. Theorem~\ref{thm:uv} states no rate for the remainder.
\end{remark}

The constant $\Lambda$ is the mass of the rescaled kernel, $\Lambda=\int_{\mathbb{R}}\kappa(|u|)\,du$ with $\kappa(z)=r^2K_r(rz)$. The proof (Appendix~\ref{ap:proofs}) has three steps. It treats each edge by the rescaling $t=s+ru$ and dominated convergence. It then controls the neighborhoods of endpoints and vertices by a bound uniform in $r$ (Lemma~\ref{lem:short}). Finally, it uses the fact that truncated edges lie at a positive distance from each other. Edges at positive distance contribute only a bounded term, $4\pi\iint\dot e\cdot\dot e'/|e-e'|^2\,ds\,dt+O(r^2)$.

Since $\Ltwo(J)>0$ for every nonzero reduced current, Theorem~\ref{thm:uv} gives $Q_r(J)\to\infty$. With $C=1/[4(2\pi)^3]$ we obtain
\begin{align}
\log\omega_r(H_J)=-\frac{\Ltwo(J)}{16\sqrt{\pi}\,r}+o(r^{-1}),\nonumber \\ \lim_{r\to0}\omega_r(H_J)=\omega_\AL(H_J).
\label{eq:ALlimit}
\end{align}
Coincident segments must be reduced first. Opposite traversals cancel, while two traversals in the same direction contribute $4l_e$ to $\Ltwo$.
In the language of Sec.~\ref{subsec:states}, Eq.~\eqref{eq:ALlimit} says that the variance of the holonomy phase of the unsmeared current \(J\) in the coarse-grained vacuum grows as \(\Ltwo(J)/(8\sqrt{\pi}\,r)\).

\subsection{Large width: the trivial limit}
\label{sec:largewidth}

For $r\to\infty$ the first expansion in Eq.~\eqref{eq:Kregimes} applies uniformly. With the chord vectors $c_e=e(l_e)-e(0)$ of the edges,
\begin{equation}
Q_r(J)=\frac{2\pi}{r^2}\Bigl|\sum_e n_e\,c_e\Bigr|^2+O(r^{-4}).
\label{eq:chords}
\end{equation}
For straight edges, $c_e\cdot c_{e'}=l_el_{e'}\cos\theta_{ee'}$, which gives the familiar sum over lengths and angles. For every closed current, $\sum_en_ec_e=\int J\,d^3x=0$, so the $r^{-2}$ term vanishes identically, and not only for $J=0$. The leading term is then a magnetic-dipole term (Proposition~\ref{prop:large}):
\begin{equation}
\begin{aligned}
Q_r(J)&=\frac{4\pi\,|m(J)|^2}{3r^4}+O(r^{-6}),\\
m(J)&=\frac12\int x\times J(x)\,d^3x,
\end{aligned}
\label{eq:dipole}
\end{equation}
so that $\omega_r(H_J)=1-|m(J)|^2/(24\pi^2r^4)+O(r^{-6})\to1=\omega_\triv(H_J)$. For a planar loop, $|m|$ is the enclosed area. Physically, $CQ_r$ is half the vacuum variance of the flux $m\cdot B$, with $B$ averaged over a region of size $r$.

Every holonomy expectation value therefore tends to one, and the limiting functional is the trivial evaluation state,
\begin{equation}
\lim_{r\to\infty}\omega_r(H_J)=\omega_\triv(H_J)=1\qquad\text{for all }J,
\label{eq:triv}
\end{equation}
which is distinct from the Ashtekar--Lewandowski state obtained in Sec.~\ref{sec:smallwidth}.

\subsection{Mode of convergence and the trivial state}
\label{subsec:convergence}

\begin{proposition}[Mode of convergence]\label{prop:convergence}
Let \(\mathcal{S}\) be the state space of \(\overline{\cH\cA}\) with the weak-\(*\) topology.
\begin{enumerate}
\item The map \(r\mapsto\omega_r\) from \((0,\infty)\) to \(\mathcal{S}\) is weak-\(*\) continuous. It extends continuously to \([0,\infty]\) with \(\omega_0:=\omega_\AL\) and \(\omega_\infty:=\omega_\triv\). That is, for every \(F\in\overline{\cH\cA}\), \(\omega_r(F)\to\omega_\AL(F)\) as \(r\downarrow0\) and \(\omega_r(F)\to\omega_\triv(F)\) as \(r\to\infty\).
\item Equivalently, \(\mu_r\to\mu_\AL\) as \(r\downarrow0\) and \(\mu_r\to\delta_{[0]}\) as \(r\to\infty\), weakly as measures on \(\AG\).
\item The convergence is not in norm: \(\|\omega_r-\omega_\AL\|=2\) for every \(r>0\).
\end{enumerate}
\end{proposition}
\begin{proof}
On characters, \(\omega_r(H_J)=e^{-CQ_r(J)}\). Theorem~\ref{thm:uv} gives \(Q_r(J)\to\infty\) for \(J\neq0\), and Proposition~\ref{prop:large} gives \(Q_r(J)\le2\pi\ell(J)^2/r^2\to0\), with \(\ell(J)\) the length of \(J\) weighted by \(|n_e|\). For \(r\ge r_0/2\), the integrand of \(Q_r\) is bounded by \(\ell(J)^2e^{-r_0^2|\mathbf k|^2/4}/|\mathbf k|\), so dominated convergence gives continuity in \(r\). Linearity extends these limits to finite combinations of characters. For general \(F\), choose a finite combination \(P\) with \(\|F-P\|<\epsilon\); since states have norm one, \(|\omega_r(F)-\omega_*(F)|\le2\epsilon+|\omega_r(P)-\omega_*(P)|\). Item~2 is the Riesz--Markov translation of item~1 \cite{BratteliRobinson1987}. For item~3, recall that for a commutative \(C^*\)-algebra \(\|\omega-\omega'\|\) equals the total-variation distance of the corresponding measures. Mutually singular probability measures are at distance \(2\), and \(\mu_r\perp\mu_\AL\) \cite[Theorem~1]{Velhinho2002InducedFockMeasures}.
\end{proof}
Since the family is bounded, the convergence is also uniform on norm-compact subsets of \(\overline{\cH\cA}\).

\textbf{The trivial state.} \(\omega_\triv\) is evaluation at the point \([0]\in\AG\), the gauge class of the zero connection; on \(\mathbb{R}^3\) every flat connection is gauge equivalent to it. Its measure is the Dirac measure \(\delta_{[0]}\), and \(\mu_r\to\delta_{[0]}\) weakly by Proposition~\ref{prop:convergence}. Since \(\omega_\triv\) is a character of \(\overline{\cH\cA}\), its GNS representation is one-dimensional: \(\mathcal{H}_\triv=\mathbb{C}\), \(\Omega_\triv=1\) and \(\pi_\triv(F)=F([0])\). The null space is the maximal ideal \(\{F:F([0])=0\}\), so \([H_J-1]_\triv=0\) for every \(J\).

The states \(\omega_\triv\) and \(\omega_\AL\) agree only on the identity. Unlike \(\omega_\triv\), the state \(\omega_\AL\) is not a character: \(\omega_\AL(H_JH_{-J})=1\), whereas \(\omega_\AL(H_J)\,\omega_\AL(H_{-J})=0\) for \(J\neq0\). Since \(\mu_\AL\) is the Haar measure of an infinite compact group, it has no atoms, so \(\delta_{[0]}\perp\mu_\AL\). Two consequences follow. First, \(\omega_\triv\) is not normal in the Ashtekar--Lewandowski representation. Second, \(\pi_\AL\) contains no copy of \(\pi_\triv\): the expansion of a vector \(\psi\) with \(H_J\psi=\psi\) for all \(J\), in the orthonormal basis of characters, has translation-invariant and square-summable coefficients, so \(\psi=0\).

\subsection{Limits of the GNS inner products}
\label{subsec:gns}

For distinct reduced currents \(J_1,\dots,J_m\), the character vectors \([H_{J_i}]_r\) have the Gram matrix \((G_r)_{ij}=\omega_r(H_{J_j-J_i})\), so that
\begin{equation}
(G_r)_{ij}=e^{-CQ_r(J_j-J_i)}\longrightarrow
\begin{cases} I_m, & r\downarrow0,\\ \mathbf{1}\mathbf{1}^{\dagger}, & r\to\infty,\end{cases}
\label{eq:gram}
\end{equation}
where \(I_m\) is the \(m\times m\) identity matrix and \(\mathbf{1}\) the column vector of ones. Consequently, for \(F=\sum_jc_jH_{J_j}\),
\begin{equation}
\lim_{r\downarrow0}\|[F]_r\|_r^2=\sum_j|c_j|^2,\qquad \lim_{r\to\infty}\|[F]_r\|_r^2=\Bigl|\sum_jc_j\Bigr|^2.
\label{eq:normlimits}
\end{equation}
In the zero-width limit distinct characters are orthonormal, as in the loop representation. In the large-width limit all character vectors coincide, since their differences are null, and the GNS space is one-dimensional. For fixed \(a,b,c\in\overline{\cH\cA}\), the matrix elements \(\langle[a]_r,\pi_r(c)[b]_r\rangle=\omega_r(a^*cb)\) have the corresponding limits. No unitary identification of the Hilbert spaces is involved: the representations at different widths are mutually disjoint \cite{Velhinho2002InducedFockMeasures}.

This parallels the polymer limits of Gaussian states in quantum mechanics \cite{CorichiVukasinacZapata2007Polymer}. There, the plane-wave inner products \(e^{-(\lambda-\alpha)^2d^2/4}\) tend to a Kronecker delta in the type-A limit and to one in the type-B limit [Eqs.~(7), (9) and (11) of Ref.~\cite{CorichiVukasinacZapata2007Polymer}]. Our zero-width limit is the analogue of type~A, and our large-width limit is the analogue of the type-B state restricted to the configuration exponentials. The roles of the widths are reversed: in Ref.~\cite{CorichiVukasinacZapata2007Polymer} orthonormality appears as the position width \(d\) grows, whereas here it appears as the smearing width \(r\) shrinks. Moreover, unlike the Weyl algebra of Ref.~\cite{CorichiVukasinacZapata2007Polymer}, \(\overline{\cH\cA}\) contains no conjugate observables, so the one-dimensional large-width representation refers to the configuration algebra only.

\subsection{Other smearing functions and the background metric}
\label{subsec:mollifier}

The two limits do not depend on the Gaussian form of the smearing.
\begin{proposition}[Other smearing functions]\label{prop:mollifier}
Let \(g\) be a real Schwartz function on \(\mathbb{R}^3\) with \(\int g=1\), let \(g_r(x)=r^{-3}g(x/r)\), and define \(\omega^g_r\) as in Eq.~\eqref{eq:omega_r} with \(J_r=g_r*J\) or, equivalently, with the vacuum coarse-grained by \(\check g_r\), where \(\check g(x)=g(-x)\). Then \(\omega^g_r(H_J)=e^{-CQ^g_r(J)}\), with
\begin{equation}
Q^g_r(J)=\int\frac{d^3k}{|\mathbf k|}\,|\hat g(r\mathbf k)|^2\,|\widetilde J(\mathbf k)|^2,
\end{equation}
where \(\hat g(\mathbf q)=\int e^{-i\mathbf q\cdot x}g(x)\,d^3x\), and:
\begin{enumerate}
\item \(0\le Q^g_r(J)\le\ell(J)^2\,r^{-2}\int|\hat g(\mathbf q)|^2|\mathbf q|^{-1}d^3q\), so that \(\omega^g_r\to\omega_\triv\) as \(r\to\infty\);
\item for every reduced graph current as in Theorem~\ref{thm:uv},
\begin{equation}
\begin{aligned}
&\lim_{r\downarrow0}rQ^g_r(J)=\sum_e n_e^2\int_0^{l_e}\Lambda_g\bigl(\dot e(s)\bigr)\,ds,\\
&\Lambda_g(u)=2\pi\int_{u^\perp}\frac{|\hat g(\mathbf q)|^2}{|\mathbf q|}\,d^2q,
\end{aligned}
\label{eq:Lambda_g}
\end{equation}
where \(u^\perp\) is the plane orthogonal to the unit vector \(u\), and \(\Lambda_g\) is continuous and strictly positive on the unit sphere; hence \(\omega^g_r\to\omega_\AL\) as \(r\downarrow0\).
\end{enumerate}
Both convergences hold in the weak-\(*\) topology of the state space of \(\overline{\cH\cA}\).
\end{proposition}
For radial \(g\), \(\Lambda_g\) is a constant and the limit is \(\Lambda_g\Ltwo(J)\); the Gaussian, \(\hat g(\mathbf q)=e^{-|\mathbf q|^2/2}\), gives \(\Lambda_g=2\pi^{5/2}\), in agreement with Theorem~\ref{thm:uv}. The proof is given in Appendix~\ref{ap:proofs}.

\textbf{Background metric.} The Fock vacuum requires a metric. Let \(h\) be another constant metric on \(\mathbb{R}^3\), used both for the vacuum and for the Gaussian smearing. A linear change of coordinates that maps \(h\) to the Euclidean metric maps the whole construction to the one studied here, so the same limits hold, with the lengths in \(\Ltwo\) measured in \(h\). If \(h\) is used only for the vacuum, while the smearing Gaussian is kept Euclidean, then in the new coordinates the smearing function is a non-radial Schwartz function of unit mass, and Proposition~\ref{prop:mollifier} applies. A curved background requires a different vacuum and is outside the scope of this paper.

\section{Discussion and conclusions}
\label{sec:discusion}

Averaging the holonomies of unsmeared loops over the Fock vacuum coarse-grained at a scale \(r\) defines a one-parameter family of states \(\omega_r\) on the holonomy \(C^*\)-algebra. Equivalently, \(\omega_r\) is the Fock vacuum evaluated on Gaussian-smeared loops. The limiting states are the Ashtekar--Lewandowski state as \(r\to0\) and the trivial evaluation state as \(r\to\infty\). The family is weak-\(*\) continuous, and the limits hold on the whole algebra (Proposition~\ref{prop:convergence}). 

The central contribution of the article is to show how the representations
of the holonomy algebra induced by the Fock vacuum at finite width (the
\(r\)-Fock representations) and the loop (Ashtekar--Lewandowski)
representation are connected through a continuous trajectory of positive
linear functionals.
 We emphasize that this continuity is understood in the weak-\(*\) topology of the state space; it does not imply the existence of a unitary map between the Hilbert spaces of the corresponding GNS representations, which are mutually disjoint \cite{Velhinho2002InducedFockMeasures}. What changes along the trajectory are the inner products: distinct characters become orthonormal at zero width and identical at large width (Sec.~\ref{subsec:gns}). This illustrates how algebraic states can be used to compare quantizations with different kinematical representations. 

The physical behavior of this family is governed by the length scale \(r\):
\begin{itemize}
    \item In the ultraviolet limit (\(r \to 0\), regime a), the self-interaction of each edge makes \(Q_r(J)\) grow as \(\Lambda\Ltwo(J)/r\) (Theorem~\ref{thm:uv}). The expectation value of each holonomy associated with a nonzero reduced current therefore tends to zero, exactly reproducing the Ashtekar--Lewandowski state \eqref{eq:ALlimit}.
    \item In the infrared limit (\(r \to \infty\), regime b), the dominant term for closed currents decays as \(r^{-4}\), governed by the magnetic moment, so that \(Q_r \to 0\). This makes all holonomies have expectation value one, recovering the trivial evaluation state \eqref{eq:triv}.
\end{itemize}

Coarse-graining by itself is invisible to the Ashtekar--Lewandowski state and can be removed for ensembles of continuous connections (Sec.~\ref{subsec:states}); the nontrivial dependence on \(r\) is a property of the Fock vacuum. Removing the coarse-graining gives the expected state on each class of observables: the Fock vacuum on smooth smeared fields and the Ashtekar--Lewandowski state on unsmeared loops (Proposition~\ref{prop:joint}). The decomposition into diagonal and cross contributions makes explicit the roles of edge intersections, tangencies, and the reduction of coincident segments. The limiting states do not depend on the shape of the edges, on the smearing function, or on the constant background metric (Sec.~\ref{subsec:mollifier}). These choices enter only the rates: through $\Ltwo$, the magnetic moment, and the constant $\Lambda_g$.

Fundamental questions remain open, such as the extension of these states to an algebra containing the conjugate electric observables and the construction of Hamiltonian dynamics. 

Within these limitations, the construction gives an explicit example of how different cyclic representations of one algebra can be related through their states, without a unitary map between their Hilbert spaces, following the approach of Ref.~\cite{CorichiVukasinacZapata2007Polymer} for polymer quantum mechanics.

 \begin{acknowledgments}
The authors used Claude (Anthropic),
[Opus 5.5 extra], to review drafts of this manuscript, and to check numerically the constants and asymptotic
expansions. The authors directed this use, verified all derivations and
numerical results, and take full responsibility for the content of the
paper.
 \end{acknowledgments}

\appendix
\section{The Dawson function: definition, properties and asymptotic behavior}
\label{ap:Dawson}

The Dawson function is defined by
\begin{equation}
D(x) := e^{-x^2}\int_0^x e^{u^2}\,du,\qquad x\in\mathbb R.
\label{eq:Dawson_def_ap}
\end{equation}
It is an odd function, \(D(-x)=-D(x)\), which vanishes at the origin. In this section we recall the properties used in the text: its integral representation, its relation to the Gaussian Fourier integral and its two asymptotic expansions.

\textbf{Integral representation:} The Dawson function also admits the sine-integral representation used in the main text:
\begin{equation}
D(x) = \frac{1}{2}\int_0^\infty e^{-t^2/4}\sin(xt)\,dt.
\label{eq:Dawson_seno}
\end{equation}
This identity is verified by differentiating both sides with respect to \(x\) and using the fact that the resulting integral is a known Gaussian; at the origin both sides vanish. Equation~\eqref{eq:Dawson_seno} relates \(D\) to the integral in Eq.~\eqref{eq:integral_angular}.

\textbf{Relation to the Gaussian Fourier integral:} The integral appearing in the main text is
\begin{equation}
I(\rho,r) := \int_0^\infty e^{-r^2k^2}\sin(k\rho)\,dk,\qquad \rho>0,\ r>0.
\label{eq:I_rho_r}
\end{equation}
Performing the change of variable \(t=2rk\), we have:
\begin{equation}
I(\rho,r) = \frac{1}{r}\,D\!\left(\frac{\rho}{2r}\right).
\label{eq:I_Dawson}
\end{equation}

\textbf{Behavior at the origin:} For \(x\to0\), the Taylor expansion of \(D\) is obtained directly from \eqref{eq:Dawson_def_ap}. Expanding \(e^{-x^2}\) and \(e^{u^2}\) to first order,
\begin{equation}
D(x) = \left(1-x^2+O(x^4)\right)\int_0^x\left(1+u^2+O(u^4)\right)du.
\label{eq:Dawson_expansion}
\end{equation}
Integrating term by term,
\begin{align}
D(x) = \left(1-x^2+O(x^4)\right)\left(x+\frac{x^3}{3}+O(x^5)\right)\nonumber \\ = x-\frac{2}{3}x^3+O(x^5),\qquad x\rightarrow 0
\label{eq:Dawson_small_ap}
\end{align}
In particular, \(D(x)\sim x\) when \(x\to0\). This is the behavior that corresponds to regime (b) of the main text, \(r\to\infty\) with \(\rho\) fixed, where the argument \(\rho/2r\to0\). For fixed \(\rho\) and large \(r\), the argument \(\rho/(2r)\) is small, so the leading term of the Dawson function is linear.

\textbf{Behavior at infinity:} For \(x\to\infty\), definition \eqref{eq:Dawson_def_ap} can be analyzed by integrating by parts. Writing
\begin{equation}
e^{u^2}\,du = d\!\left(\frac{e^{u^2}}{2u}\right) + \frac{e^{u^2}}{2u^2}\,du,
\label{eq:Dawson_identidad}
\end{equation}
and introducing a lower cutoff \(\varepsilon>0\) to avoid the singularity at \(u=0\), we obtain
\begin{equation}
\begin{aligned}
D_\varepsilon(x)&:= e^{-x^2}\int_\varepsilon^x e^{u^2}\,du \\
&= e^{-x^2}\left[\frac{e^{u^2}}{2u}\right]_{u=\varepsilon}^{u=x}
+ \frac{1}{2}\int_\varepsilon^x e^{-x^2}\frac{e^{u^2}}{u^2}\,du \\
&= \frac{1}{2x} - \frac{e^{\varepsilon^2-x^2}}{2\varepsilon}
+ \frac{1}{2}\int_\varepsilon^x e^{-(x^2-u^2)}\frac{du}{u^2}.
\label{eq:Dawson_partes}
\end{aligned}
\end{equation}
The last two terms diverge separately when \(\varepsilon\to0^+\), but their sum has a finite limit. Indeed, separating the dominant part of the integrand,
\begin{equation}
\frac{1}{2}\int_\varepsilon^x e^{-(x^2-u^2)}\frac{du}{u^2}
= \frac{e^{-x^2}}{2}\int_\varepsilon^x\frac{du}{u^2}
+ \frac{e^{-x^2}}{2}\int_\varepsilon^x\frac{e^{u^2}-1}{u^2}\,du,
\label{eq:Dawson_separa}
\end{equation}
and using \(\int_\varepsilon^x u^{-2}\,du = 1/\varepsilon - 1/x\), the sum of the divergent terms is
\begin{equation}
-\frac{e^{\varepsilon^2-x^2}}{2\varepsilon}
+ \frac{e^{-x^2}}{2\varepsilon}
= \frac{e^{-x^2}}{2\varepsilon}\left(1 - e^{\varepsilon^2}\right)
= -\frac{\varepsilon}{2}\,e^{-x^2} + O(\varepsilon^3),
\label{eq:Dawson_cancelacion}
\end{equation}
where \(e^{\varepsilon^2}=1+\varepsilon^2+O(\varepsilon^4)\) has been used; this sum vanishes as \(\varepsilon\to0^+\). Taking \(\varepsilon\to0^+\) we obtain
\begin{equation}
D(x) = \frac{1}{2x} - \frac{e^{-x^2}}{2x}
+ \frac{e^{-x^2}}{2}\int_0^x\frac{e^{u^2}-1}{u^2}\,du.
\label{eq:Dawson_exacto}
\end{equation}
The term \(e^{-x^2}/(2x)\) is exponentially small for \(x\to\infty\). To estimate the remaining integral, we split \([0,x]\) into \([0,x/2]\) and \([x/2,x]\). On the first interval \((e^{u^2}-1)/u^2\le e^{x^2/4}\), so its contribution to Eq.~\eqref{eq:Dawson_exacto} is at most \((x/4)\,e^{-3x^2/4}\), which is exponentially small. In \([x/2,x]\), the change \(w=x-u\in[0,x/2]\) gives
\begin{equation}
\int_{x/2}^x \frac{e^{u^2}-1}{u^2}\,du = \int_0^{x/2} \frac{e^{(x-w)^2}-1}{(x-w)^2}\,dw,
\label{eq:Dawson_region2}
\end{equation}
and for small \(w\), \(e^{(x-w)^2}=e^{x^2}e^{-2xw+w^2}\) and \((x-w)^{-2}=x^{-2}(1+O(w/x))\), so that the dominant integral is
\begin{equation}
\frac{e^{x^2}}{x^2}\int_0^{x/2} e^{-2xw}\,dw
= \frac{e^{x^2}}{x^2}\cdot\frac{1}{2x}\left(1+O(x^{-1})\right).
\label{eq:Dawson_region2b}
\end{equation}
Multiplying by the prefactor \(e^{-x^2}/2\) gives a contribution of order \(x^{-3}\). Combining both terms,
\begin{equation}
D(x) = \frac{1}{2x} + O(x^{-3}),\qquad x\to\infty.
\label{eq:Dawson_large_ap}
\end{equation}
In particular, \(D(x)\sim 1/(2x)\) when \(x\to\infty\). This is the behavior that corresponds to regime (a) of the main text, \(r\to0\) with \(\rho>0\) fixed. For fixed \(\rho>0\) and small \(r\), \((1/r)D(\rho/2r)\) behaves as \(1/\rho\), independently of \(r\) in the dominant term. The expansion does not hold uniformly near \(\rho=0\) (Sec.~\ref{sec:regimes}).

\begin{figure}[h]
\centering
\includegraphics[width=0.75\columnwidth]{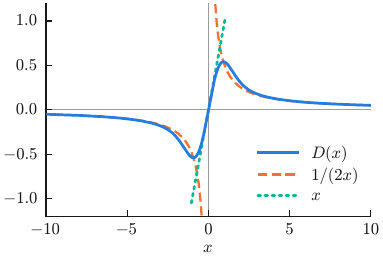}
\caption{The Dawson function \(D(x)\) (solid), its large-\(|x|\) asymptote \(1/(2x)\) (dashed) and its small-\(x\) behavior \(D(x)\approx x\) (dotted).}
\label{fig:Dawson}
\end{figure}
\vspace{1em}
\textbf{Substitution of the asymptotic expansions in the integrals of the main text:}
The expansions in Eqs.~\eqref{eq:Dawson_small_ap} and \eqref{eq:Dawson_large_ap} are used to analyze the limits of the quadratic form \(Q_r(J)\) of Eq.~\eqref{eq:Qr_descomp}. When substituting them into the double integral~\eqref{eq:Qr_ee}, the error terms of the expansion are also integrated, and their final order depends both on the Dawson expansion and on the factors of \(r\) that multiply the integral.

For \textbf{regime (b)} (\(r\to\infty\), with \(\rho/2r\to0\)), we use \eqref{eq:Dawson_small_ap}:
\begin{equation}
D\left(\frac{\rho}{2r}\right) = \frac{\rho}{2r} + O\left(\frac{\rho^3}{r^3}\right),
\end{equation}
uniformly on a compact graph. Substituting this expansion into Eq.~\eqref{eq:Qr_ee}, the factors \(1/r\) and \(1/\rho\) in the kernel combine with \(\rho/(2r)\) from the Dawson function. The error term integrates to a constant multiplied by \(r^{-3}\), and the prefactor \(1/r\) gives a remainder of order \(r^{-4}\). Since \(\int_0^{l_e}\!\int_0^{l_{e'}}\dot e(s)\cdot\dot e'(t)\,ds\,dt=c_e\cdot c_{e'}\), with \(c_e\) the chord of edge \(e\),
\begin{equation}
Q_r^{e,e'}(J) = \frac{2\pi}{r^2}\, c_e\cdot c_{e'} + O(r^{-4}),
\end{equation}
and, for straight edges, \(c_e\cdot c_{e'}=l_el_{e'}\cos\theta\). This gives Eq.~\eqref{eq:chords}.

For \textbf{regime (a)} (\(r\to0\), with \(\rho/2r\to\infty\)), we use \eqref{eq:Dawson_large_ap}:
\begin{equation}
D\left(\frac{\rho}{2r}\right) = \frac{r}{\rho} + O\left(\frac{r^3}{\rho^3}\right),
\end{equation}
and the kernel becomes
\begin{equation}
K_r(\rho)=\frac{4\pi}{\rho^2}+O\Bigl(\frac{r^2}{\rho^4}\Bigr).
\end{equation}
This expansion holds only where \(\rho\gg r\), for example between edges at a positive distance, which therefore give bounded contributions as \(r\to0\). It cannot be integrated across the diagonal \(\rho=0\), where the leading term of order \(1/r\) originates (Sec.~\ref{sec:regimes} and Appendix~\ref{ap:proofs}).

\section{Proofs of the width limits}
\label{ap:proofs}

\subsection{Reduced graph currents}
Let $\Gamma$ be a finite embedded graph in $\mathbb{R}^3$. After subdivision, each edge is an injective regular $C^1$ arc $\gamma_e:[0,l_e]\to\mathbb{R}^3$ (the parametrization $e(s)$ of Eq.~\eqref{eq:J_grafo}) with $|\gamma_e'|=1$ and distinct endpoints. Images of different edges meet only at common endpoints, and arbitrary angles and tangential contacts are allowed at the vertices. Coincident segments are combined with their signed multiplicities before the graph is formed. For integers $n_e$, the reduced current and its squared-multiplicity length are
\begin{equation}
\begin{split}
J^a(x)&=\sum_en_e\int_0^{l_e}\gamma_e'^{\,a}(s)\,\delta^{(3)}\bigl(x-\gamma_e(s)\bigr)\,ds,\\
\Ltwo(J)&=\sum_en_e^2l_e .
\end{split}
\end{equation}
For products of closed-loop holonomies $J$ is closed. The estimates below also apply to open currents, which appear only as auxiliary objects in the proof.

\subsection{Kernel bounds and positivity}
For real finite vector-valued measures $U$ and $V$, define
\begin{equation}
\begin{split}
B_r(U,V)&=\mathrm{Re}\int\frac{d^3k}{|k|}\,e^{-r^2|k|^2}\,\widetilde U(k)\cdot\overline{\widetilde V(k)},\\
Q_r(U)&=B_r(U,U).
\end{split}
\label{eq:Br}
\end{equation}
The Fourier weight is nonnegative, so $|B_r(U,V)|\le Q_r(U)^{1/2}Q_r(V)^{1/2}$. This form contains the full vector norm, without a transverse projector. It agrees with the physical exponent for closed currents, and we use it for the auxiliary pieces of cut edges. The kernel has the scaling form
\begin{equation}
\begin{split}
K_r(d)&=r^{-2}\kappa(d/r),\qquad \kappa(0)=2\pi,\\
\kappa(z)&=\frac{4\pi}{z}D(z/2)=2\pi\int_0^1e^{-z^2(1-v^2)/4}\,dv .
\end{split}
\end{equation}
Hence $\kappa$ is positive and nonincreasing. Using $1-v^2\ge1-v$,
\begin{equation}
\begin{split}
0\le\kappa(z)&\le\min\{2\pi,\,8\pi/z^2\}\le\frac{10\pi}{1+z^2},\\
K_r(d)&\le\frac{10\pi}{r^2+d^2},\qquad K_r(d)\le\frac{8\pi}{d^2}.
\end{split}
\label{eq:Kbound}
\end{equation}
By Tonelli's theorem, the mass of the one-dimensional scaled kernel is
\begin{equation}
\begin{split}
\Lambda&:=\int_{\mathbb{R}}\kappa(|u|)\,du=2\pi\int_0^1dv\int_{\mathbb{R}}e^{-u^2(1-v^2)/4}du\\
&=4\pi^{3/2}\int_0^1\frac{dv}{\sqrt{1-v^2}}=2\pi^{5/2}.
\end{split}
\end{equation}

\subsection{Short edge pieces}
\begin{lemma}\label{lem:short}
Let $\gamma:[0,l]\to\mathbb{R}^3$ be an injective, arclength-parametrized $C^1$ edge.
\begin{enumerate}
\item There is $\eta>0$ such that $|\gamma(s)-\gamma(t)|\ge\eta|s-t|$ for all $s,t$. If, moreover, $\gamma'$ is Lipschitz with $|\gamma''|\le K$ almost everywhere, one may take
\begin{equation}
\begin{split}
\eta&=\min\Bigl\{\frac2\pi,\ \frac{\Delta}{l}\Bigr\},\\
\Delta&=\min\Bigl\{|\gamma(s)-\gamma(t)|:\ |s-t|\ge\frac{\pi}{2K}\Bigr\},
\end{split}
\label{eq:eta}
\end{equation}
with $\Delta=\infty$ if $l\le\pi/(2K)$.
\item If $X_I$ is the current of the restriction to a subinterval $I$, then for all $r>0$
\begin{equation}
0\le rQ_r(X_I)\le\beta\,|I|,\qquad \beta=\frac{10\pi^2}{\eta}.
\label{eq:short}
\end{equation}
\end{enumerate}
\end{lemma}
\begin{proof}
For item~1, uniform continuity of $\gamma'$ gives a chord-to-arclength ratio of at least $1/2$ near the diagonal, and injectivity and compactness give a positive minimum away from it. Under the curvature bound, the tangent turns through an angle of at most $K|u-s|$. Hence, for $0\le t-s\le\pi/(2K)$,
\begin{equation}
\begin{split}
|\gamma(t)-\gamma(s)|&\ge\int_s^t\cos K(u-s)\,du\\
&=\frac{\sin K(t-s)}{K}\ge\frac2\pi(t-s).
\end{split}
\end{equation}
For $|s-t|\ge\pi/(2K)$, $|\gamma(s)-\gamma(t)|\ge\Delta\ge(\Delta/l)|s-t|$. For item~2, positivity follows from Eq.~\eqref{eq:Br}. The upper bound follows from $|\gamma'(s)\cdot\gamma'(t)|\le1$, Eq.~\eqref{eq:Kbound} and item~1:
\begin{equation}
Q_r(X_I)\le10\pi\int_I\!ds\int_I\!dt\,\frac{1}{r^2+\eta^2(s-t)^2}\le\frac{10\pi^2}{\eta\,r}|I|. \qedhere
\end{equation}
\end{proof}

\subsection{One edge}
\begin{lemma}\label{lem:diagonal}
For each edge as in Lemma~\ref{lem:short}, and for each fixed subinterval of length $L$, $\lim_{r\downarrow0}rQ_r=\Lambda L$.
\end{lemma}
\begin{proof}
Setting $t=s+ru$,
\begin{equation}
\begin{split}
rQ_r(X_{[0,l]})={}&\int_0^l\!ds\int_{\mathbb{R}}\!du\;\mathbf{1}_{\{0\le s+ru\le l\}}\\
&\times\gamma'(s)\cdot\gamma'(s+ru)\,\kappa\Bigl(\frac{|\gamma(s+ru)-\gamma(s)|}{r}\Bigr).
\end{split}
\end{equation}
For $0<s<l$ and fixed $u$, the integrand tends to $\kappa(|u|)$. By Eqs.~\eqref{eq:Kbound} and~\eqref{eq:eta} it is bounded by $10\pi/(1+\eta^2u^2)$, which is integrable on $[0,l]\times\mathbb{R}$. Dominated convergence then gives the result.
\end{proof}

\subsection{Proof of Theorem~\ref{thm:uv}}
\begin{proof}
If $J=0$ there is nothing to prove. Otherwise, discard the edges with $n_e=0$, let $N$ be the number of remaining edges, and choose $0<\delta<\frac12\min_el_e$. Remove an arclength $\delta$ from both ends of each edge: $J=J_\delta+R_\delta$, where $R_\delta$ is the sum of the $2N$ end pieces. Let $\beta_e$ be the constant of Lemma~\ref{lem:short} for the edge $e$. The Cauchy--Schwarz inequality for $B_r$ and Eq.~\eqref{eq:short} give, for every $r>0$,
\begin{equation}
\begin{split}
rQ_r(J_\delta)&\le M=N\sum_en_e^2\beta_el_e,\\
rQ_r(R_\delta)&\le b_\delta=4N\delta\sum_en_e^2\beta_e,
\end{split}
\end{equation}
and hence
\begin{equation}
|rQ_r(J)-rQ_r(J_\delta)|\le2\sqrt{Mb_\delta}+b_\delta=:\varepsilon_\delta\longrightarrow0\quad(\delta\downarrow0).
\label{eq:edelta}
\end{equation}
This bound is uniform in $r$ and does not involve the vertex angles. Under the curvature hypothesis of Lemma~\ref{lem:short}, it is explicit in $l_e$, $K_e$, $\Delta_e$, $n_e$ and $N$. For fixed $\delta$, distinct truncated edges are disjoint compact sets at a distance $d_{ef}(\delta)>0$. Equation~\eqref{eq:Kbound} then gives $|B_r(X_{e,\delta},X_{f,\delta})|\le8\pi l_el_f/d_{ef}(\delta)^2$, so these cross terms, multiplied by $r$, vanish as $r\downarrow0$. By Lemma~\ref{lem:diagonal}, $rQ_r(J_\delta)\to\Lambda\sum_en_e^2(l_e-2\delta)$. Therefore
\begin{equation}
\limsup_{r\downarrow0}\bigl|rQ_r(J)-\Lambda\Ltwo(J)\bigr|\le\varepsilon_\delta+2\Lambda\delta\sum_en_e^2,
\end{equation}
and letting $\delta\downarrow0$ proves Eq.~\eqref{eq:uv}. The order of the limits is essential: first $r\downarrow0$ at fixed $\delta$, then $\delta\downarrow0$. This is why tangential contacts do not affect the leading term.
\end{proof}

\subsection{Consequences for the loop state}
For a reduced graph, $J\neq0$ implies that some $n_e\neq0$, so $\Ltwo(J)>0$ and $Q_r(J)\to\infty$. Subdivision and reversal of the reference orientation leave $\Ltwo$ unchanged. In the piecewise-analytic category, every character current admits such a finite graph refinement: intersections and overlapping analytic subarcs are resolved by refinement and signed reduction. Multiplying Eq.~\eqref{eq:uv} by $C$ gives $C\Lambda=2\pi^{5/2}/[4(2\pi)^3]=1/(16\sqrt\pi)$, which is Eq.~\eqref{eq:ALlimit}.

\subsection{Large width}
\begin{proposition}\label{prop:large}
Let $\ell(J)$ be the length of $J$ weighted by $|n_e|$. Then:
\begin{enumerate}
\item $0\le Q_r(J)\le2\pi\ell(J)^2/r^2$;
\item Eq.~\eqref{eq:chords} holds for every finite current;
\item Eq.~\eqref{eq:dipole} holds for every closed current.
\end{enumerate}
\end{proposition}
\begin{proof}
For item~1, $|\Jt(k)|\le\ell(J)$ gives $Q_r\le4\pi\ell^2\int_0^\infty ke^{-r^2k^2}dk=2\pi\ell^2/r^2$. For item~2, the first expansion in Eq.~\eqref{eq:Kregimes} is uniform on the bounded support of $J$, and $\int\!\!\int\gamma_e'(s)\cdot\gamma_f'(t)\,ds\,dt=c_e\cdot c_f$.

For item~3, translate $J$ so that it lies in a ball of radius $R$ about the origin; neither $|\Jt|$ nor $m$ changes. Expanding $e^{-ik\cdot x}$ to second order,
\begin{equation}
\begin{split}
\Jt_a(k)&=\int J_a-ik_b\int x_bJ_a+V_a(k)+\rho_a(k),\\
|V(k)|&\le\tfrac12\ell R^2|k|^2,\qquad |\rho(k)|\le\tfrac16\ell R^3|k|^3 .
\end{split}
\end{equation}
Closure gives $\int J_a=0$ and $\int(x_bJ_a+x_aJ_b)=0$, so the first-order term equals $i\,k\times m$. Since $V$ is real and $i\,k\times m$ is imaginary, $\bigl||\Jt|^2-|k\times m|^2\bigr|\le c_J|k|^4$ for $|k|\le1$, and the same bound with a larger constant holds for $|k|\ge1$. Hence $Q_r(J)=\frac{8\pi}{3}|m|^2\int_0^\infty k^3e^{-r^2k^2}dk+O(r^{-6})=\frac{4\pi|m|^2}{3r^4}+O(r^{-6})$.
\end{proof}

\subsection{Relation to established Fourier asymptotics}
Theorem~\ref{thm:uv} also follows from Strichartz's Gaussian asymptotics for regular measures~\cite{Strichartz1989BesicovitchWiener,Strichartz1990FourierAsymptotics}. Write $J=g\,\nu$, where $\nu$ is the one-dimensional Hausdorff measure on the union of the edges and $g=n_e\gamma_e'$. By Lemma~\ref{lem:short}, $\nu(B_\rho(x))\le c_\Gamma\rho$, and the length density tends to one almost everywhere, regardless of the vertex angles. Theorems~5.1 and~5.5 of Ref.~\cite{Strichartz1990FourierAsymptotics}, applied componentwise, give
\begin{equation}
\begin{split}
H(t)&:=\int e^{-t|k|^2}|\Jt(k)|^2d^3k,\\
tH(t)&\longrightarrow2\pi^2\Ltwo(J),\qquad H(t)\le M_H/t .
\end{split}
\end{equation}
The Laplace representation $|k|^{-1}=\pi^{-1/2}\int_0^\infty s^{-1/2}e^{-s|k|^2}ds$ and the substitution $s=r^2u$ give $rQ_r(J)=\pi^{-1/2}\int_0^\infty u^{-1/2}r^2H(r^2(1+u))\,du$. Dominated convergence, together with $\int_0^\infty u^{-1/2}(1+u)^{-1}du=\pi$, then yields $\Lambda\Ltwo(J)$. This is a deduction from published results, not a separate priority claim.

\subsection{Other smearing functions}
\label{ap:mollifier}
\begin{proof}[Proof of Proposition~\ref{prop:mollifier}]
Put \(\Phi=|\hat g|^2\). Since \(g\) is a real Schwartz function, \(\Phi\) is an even, nonnegative Schwartz function with \(\Phi(0)=1\). The map \(J\mapsto g_r*J\) is injective on reduced currents: \(\widetilde J\) is real-analytic and not identically zero for \(J\neq0\), while \(\hat g(r\mathbf k)\neq0\) near \(\mathbf k=0\). Hence \(\omega^g_r\) is defined on \(\overline{\cH\cA}\) exactly as \(\omega_r\), and it is a state.

\emph{Item 1.} From \(|\widetilde J(\mathbf k)|\le\ell(J)\) and the substitution \(\mathbf q=r\mathbf k\), \(Q^g_r(J)\le\ell(J)^2\int d^3k\,\Phi(r\mathbf k)/|\mathbf k|=\ell(J)^2r^{-2}\int d^3q\,\Phi(\mathbf q)/|\mathbf q|\), and the integral is finite. Hence \(\omega^g_r(H_J)\to1\); the extension to \(\overline{\cH\cA}\) is as in Proposition~\ref{prop:convergence}.

\emph{Kernel.} As for the Gaussian, \(Q^g_r(U)=B^g_r(U,U)\) with a nonnegative Fourier weight, and
\begin{equation}
\begin{aligned}
B^g_r(U,V)&=\iint dU(x)\cdot dV(y)\,K^g_r(x-y),\\
K^g_r(y)&=r^{-2}\kappa_g(y/r),\qquad
\kappa_g(y)=\int d^3q\,\frac{\Phi(\mathbf q)}{|\mathbf q|}\,e^{i\mathbf q\cdot y}.
\end{aligned}
\end{equation}
Since \(\Phi/|\mathbf q|\) is integrable, \(\kappa_g\) is real, even, continuous and bounded by \(c_0=\int\Phi/|\mathbf q|\). For its decay, recall that the Fourier transform of \(1/|\mathbf q|\) is \(4\pi/|y|^2\); hence
\begin{equation}
\begin{aligned}
\kappa_g(y)&=\frac{1}{(2\pi)^3}\int d^3z\,\check\Phi(z)\,\frac{4\pi}{|y-z|^2},\\
\check\Phi(z)&=\int d^3q\,\Phi(\mathbf q)\,e^{i\mathbf q\cdot z},
\end{aligned}
\end{equation}
with \(\check\Phi\) a Schwartz function; both sides are continuous, so the identity holds pointwise. For \(|y|\ge1\), the region \(|z|\le|y|/2\) contributes at most \(16\pi\|\check\Phi\|_{L^1}/[(2\pi)^3|y|^2]\). The region \(|z|>|y|/2\) contributes at most \(C(1+|y|)^{-2}\), by \(|\check\Phi(z)|\le C'(1+|z|)^{-6}\) and \(\sup_y\int d^3z\,(1+|z|)^{-4}|y-z|^{-2}<\infty\). Hence \(|\kappa_g(y)|\le c_g/(1+|y|^2)\) for some constant \(c_g\), and \(|K^g_r(y)|\le c_g/(r^2+|y|^2)\le c_g/|y|^2\).

\emph{Line integrals.} For a unit vector \(u\), \(t\mapsto\kappa_g(tu)\) is integrable. With a Gaussian regulator and Fubini's theorem,
\begin{equation}
\int dt\,e^{-\epsilon t^2}\kappa_g(tu)=\int d^3q\,\frac{\Phi(\mathbf q)}{|\mathbf q|}\,\sqrt{\frac{\pi}{\epsilon}}\,e^{-(\mathbf q\cdot u)^2/(4\epsilon)} .
\end{equation}
As \(\epsilon\to0\), the left-hand side tends to \(\int\kappa_g(tu)\,dt\) by dominated convergence. On the right-hand side, \(\sqrt{\pi/\epsilon}\,e^{-q_\parallel^2/(4\epsilon)}\) is an approximate identity of mass \(2\pi\) in \(q_\parallel=\mathbf q\cdot u\), and \(q_\parallel\mapsto\int_{u^\perp}d^2q_\perp\,\Phi(\mathbf q)/|\mathbf q|\) is bounded and continuous; hence the right-hand side tends to \(\Lambda_g(u)\). Continuity of \(\Lambda_g\) on the sphere follows by dominated convergence, and positivity from \(\Phi>1/2\) on a ball \(|\mathbf q|<\delta\), which gives \(\Lambda_g(u)\ge2\pi^2\delta\).

\emph{Item 2.} The proofs of Lemmas~\ref{lem:short} and~\ref{lem:diagonal} and of Theorem~\ref{thm:uv} use only three properties of the kernel: the positivity of the Fourier weight, a bound \(|\kappa(y)|\le c/(1+|y|^2)\) with \(\kappa\) continuous, and the line integrals of \(\kappa\). With \(\kappa_g\) in place of \(\kappa\) they apply verbatim, with \(10\pi\) and \(8\pi\) replaced by \(c_g\). Since \(\kappa_g\) depends on the direction of its argument, the limit in Lemma~\ref{lem:diagonal} becomes \(\int_0^l\Lambda_g(\gamma'(s))\,ds\). This gives Eq.~\eqref{eq:Lambda_g}. Since \(\Lambda_g\ge\min_{S^2}\Lambda_g>0\), the limit is positive for every nonzero reduced current, so \(\omega^g_r(H_J)\to0\); the weak-\(*\) extension is as in Proposition~\ref{prop:convergence}.
\end{proof}
The proof uses \(g\) only through \(\Phi=|\hat g|^2\): it requires \(\Phi(0)=1\), \(\int\Phi/|\mathbf q|<\infty\), and \(|\check\Phi(z)|\le C(1+|z|)^{-6}\). These conditions also hold for the exponential mollifier \(g(x)=e^{-|x|}/(8\pi)\), which is not a Schwartz function, with \(\Phi(\mathbf q)=(1+|\mathbf q|^2)^{-4}\) and \(\Lambda_g=5\pi^3/8\approx19.379\). For a unit segment, direct numerical evaluation gives \(rQ^g_r=19.354\) at \(r=10^{-4}\).

% Bibliography embedded in the source, so no .bib or .bbl file is needed.

\end{document}